\documentclass[aps, prl, reprint, superscriptaddress, footinbib]{revtex4-2}

\usepackage[utf8]{inputenc}
\usepackage[nopatch=toc]{microtype}
\usepackage{csquotes}
\usepackage{graphicx}
\usepackage{amsmath,amssymb}
\usepackage{mathtools}
\usepackage{physics}
\usepackage{bm}
\usepackage[bb=dsfontserif]{mathalpha}
\usepackage[colorlinks, allcolors=blue]{hyperref}
\usepackage[english,capitalise]{cleveref}

\makeatletter
\@ifundefined{XR@addURL}{}{%
  \let\XR@addURL@orig\XR@addURL
  \def\XR@addURL#1{\XR@firstgroup#1\relax\XR@end{#1}}%
  \def\XR@firstgroup#1#2\XR@end#3{\XR@testbracket#1\relax\XR@stop{#3}}%
  \def\XR@testbracket#1#2\XR@stop#3{\ifx[#1\unexpanded{#3}\else\XR@addURL@orig{#3}\fi}%
}
\makeatother
\input{xref_suppl}

\crefformat{figure}{Fig.~#2#1#3}
\crefformat{equation}{(#2#1#3)}
\crefrangeformat{equation}{(#3#1#4) to (#5#2#6)}
\crefmultiformat{equation}{(#2#1#3)}{ and (#2#1#3)}{, (#2#1#3)}{ and (#2#1#3)}

\makeatletter
\NewCommandCopy\old@cref\cref
\RenewDocumentCommand{\cref}{o m}{%
  \in@{S-}{#2}%
  \ifin@
    \begingroup
    \hypersetup{hidelinks}%
    \expandafter\def\csname cref@equation@format\endcsname##1##2##3{Eq.~##2##1##3}%
    \expandafter\def\csname crefrange@equation@format\endcsname##1##2##3##4##5##6{Eq.~##3##1##4 to Eq.~##6##2##5}%
    \expandafter\def\csname cref@equation@format@first\endcsname##1##2##3{Eq.~##2##1##3}%
    \expandafter\def\csname cref@equation@format@second\endcsname##1##2##3{ and Eq.~##2##1##3}%
    \expandafter\def\csname cref@equation@format@middle\endcsname##1##2##3{, Eq.~##2##1##3}%
    \expandafter\def\csname cref@equation@format@last\endcsname##1##2##3{ and Eq.~##2##1##3}%
    \IfNoValueTF{#1}{\old@cref{#2}}{\old@cref[#1]{#2}}%
    \endgroup
  \else
    \IfNoValueTF{#1}{\old@cref{#2}}{\old@cref[#1]{#2}}%
  \fi
}
\makeatother

\let\vec\bm
\let\mat\mathbf
\newcommand{\up}{{\uparrow}}
\newcommand{\dw}{{\downarrow}}
\newcommand{\down}{{\downarrow}}
\newcommand{\x}{\times}
\newcommand{\iu}{\mathrm{i}}
\newcommand*{\rb}[1]{\ensuremath{_{\mathrm{#1}}}}

\begin{document}

\title{Fate of the Green's function zeros in Mott antiferromagnets}

\author{Francesco~Valerio~Servilio}
\affiliation{Institut f{\"u}r Theoretische Physik und Astrophysik and W{\"u}rzburg-Dresden Cluster of Excellence ctd.qmat, Universit{\"a}t W{\"u}rzburg, 97074 W{\"u}rzburg, Germany}

\author{Carl Lehmann}
\affiliation{Institut f{\"u}r Theoretische Physik und Astrophysik and W{\"u}rzburg-Dresden Cluster of Excellence ctd.qmat, Universit{\"a}t W{\"u}rzburg, 97074 W{\"u}rzburg, Germany}

\author{Lorenzo~Del~Re}
\affiliation{Institut f{\"u}r Theoretische Physik und Astrophysik and W{\"u}rzburg-Dresden Cluster of Excellence ctd.qmat, Universit{\"a}t W{\"u}rzburg, 97074 W{\"u}rzburg, Germany}

\author{Lorenzo~Crippa}
\affiliation{I. Institute of Theoretical Physics, Universit{\"a}t Hamburg, Notkestra{\ss}e 9-11, 22607 Hamburg, Germany}

\author{Alessandro~Toschi}
\affiliation{Institute of Solid State Physics, TU Wien, 1040 Vienna, Austria}

\author{Giorgio~Sangiovanni}
\affiliation{Institut f{\"u}r Theoretische Physik und Astrophysik and W{\"u}rzburg-Dresden Cluster of Excellence ctd.qmat, Universit{\"a}t W{\"u}rzburg, 97074 W{\"u}rzburg, Germany}

\date{\today}

\begin{abstract}
Mott insulators are phases of matter in which the spectral gap is not a consequence of the Pauli principle but of the strong electrostatic repulsion.
In the paramagnetic phase, the Mott gap is intrinsically linked to in-gap Green's function zeros, whose role has been recently studied in connection to the violation of the Luttinger theorem and to topology in interacting systems.
Yet, it is less clear whether these features play a role in the thermodynamically stable phases at low temperatures, often characterized by long-range orders.
Here, we answer this question by studying the antiferromagnetic phase of a Hubbard model with
high coordination number and large interaction, unveiling the existence of an emerging energy scale below the N\'eel temperature, down to which isolated in-gap zeros persist in the long-range ordered phase.

\end{abstract}

\maketitle

\noindent
{\it Introduction} --- One of the most striking manifestations of strong electronic correlation in the non-perturbative regime is Mott insulators~\cite{Imada1998,Georges1996}.
This phase of matter is characterized by strong on-site magnetic response -- local-moment formation -- and a spectral gap of the order of the Coulomb electrostatic repulsion $U$. A distinct feature of such a gap is the insensitivity of its amplitude against broad variations of temperature (of order $U$) and changes of the ground-state symmetry~\cite{Taranto2012, sangiovanniPRB2006}.
A typical example of the latter is the emergence of antiferromagnetic (AF) long-range order, which constitutes one way with which the system can quench the larger residual entropy of the Mott paramagnet (PM) in the low-temperature limit.
The protection of the spectral gap size in spite of the change of its nature across the AF N\'eel temperature ($T\rb{N}$) implies that the gap of a Mott AF cannot be controlled by the staggered magnetization only: this, at odds with the spectral gap behavior, gets indeed gradually smaller upon increasing temperature and eventually vanishes at $T\rb{N}$~\cite{Vecchio2013}, as does a gap induced by the AF order alone, unlike the Mott gap~\cite{Ye2023}.
Since in a magnet the magnetization directly enters most of the electronic observables, such robustness of the spectral gap over a broad temperature range
comes as a surprise.
This raises the question of which microscopic mechanism renders the gap evolution essentially independent of the magnetization.

\noindent
{\it Green's function zeros} --- Microscopic information on the spectral properties is encoded in the single-particle electron propagator $G(\vec{k},\omega)$, i.e. the Green's function of momentum $\vec{k}$ and frequency $\omega$. For the paramagnetic phase, it is known~\cite{Stanescu2007,Wagner2023} that, when both real and imaginary parts of $G(\vec{k},\omega)$ simultaneously vanish at a given $\omega$, a spectral gap opens, i.e. Im$G(\vec{k},\omega)$ vanishes in a finite energy around that frequency.
By looking at the Dyson equation, one can easily realize how this reflects a non-perturbative singularity in the $\omega$-dependence of the imaginary part of the self-energy Im$\Sigma$. In other words, this spectral gap cannot be captured within a static mean-field description and does not require symmetry breaking and long-range order~\cite{Stanescu2007}, that are instead usually related to constant shifts in the real part of $\Sigma$.
In particular, if Im$\Sigma$ diverges as $\sim \! U^2/\omega$ at small frequencies, a Mott spectral gap of size $\sim \! U$ opens at the Fermi level.
In multi-orbital systems or in a lattice with basis, the generalization of this criterion involves the determinant of $\mat G(\vec{k},\omega)$, written as a matrix in the orbital and/or sublattice indices~\cite{Wagner2023}.
\begin{figure}[b!]
    \centering
    \includegraphics[width=\columnwidth]{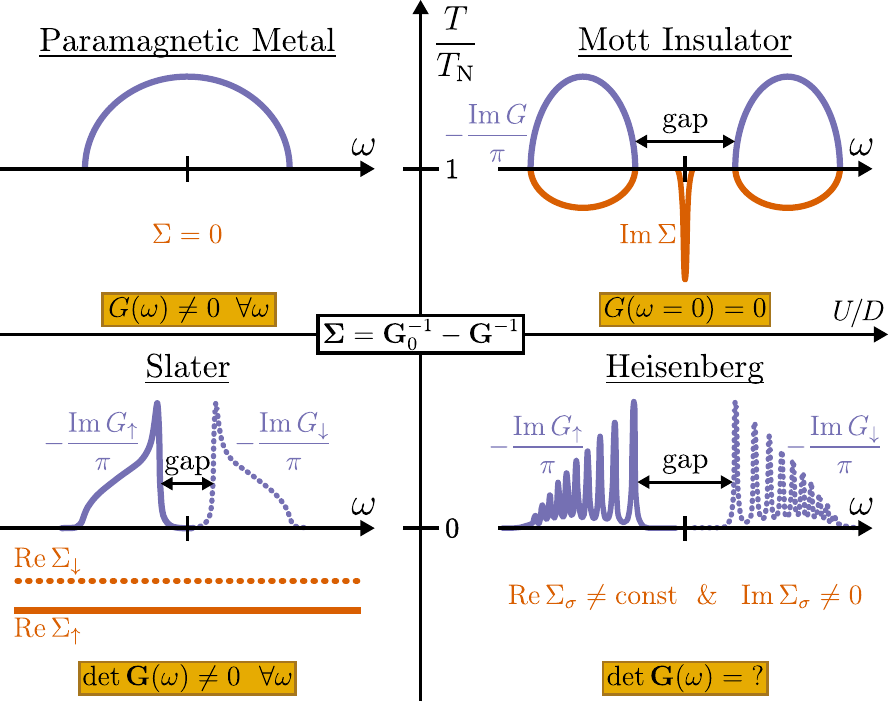}
    \caption{Spectral properties of the half-filled Hubbard model in a $T$ versus $U$ sketch. From left to right, the interaction $U$ grows from weak to strong coupling; from top to bottom, the system is cooled down from the N\'eel temperature $T\rb N$. Purple lines sketch the local spectral function, orange lines the corresponding self-energy; in the paramagnetic panels the two spin components overlap. The focus of this work is the evolution of the GFZ, i.e. of the singularity of $\Sigma$, from the paramagnetic Mott insulator (top right) down to the zero-temperature antiferromagnet (bottom right). }
    \label{fig:sketch}
\end{figure}
Recently, an intense debate on the physical meaning of Green's function zeros (GFZs) and on the definition of topological invariants through GFZs has permeated the literature~\cite{altshuler_luttinger_1998,dzyaloshinskii_consequences_2003,bertholdPRL2006,Yang2006,rosch_breakdown_2007,Stanescu2007,sakai_evolution_2009,sakai_doped_2010,Gurarie2011,Gurarie_2011_2,volovik_topology_2012,wang_PRB_2012,Dave_2013,manmana_topological_2012,pudleiner_momentum_2016,Volovik_2018,parameswaran_topological_2019,fabrizio_emergent_2022,FabrizioPRL2023,Zhao_2023,setty_symmetry_2023,setty_electronic,gavensky_connecting_2023,Blason2023,Pasqua_2024,gleis_PRX_2024,Bollmann_2024,WagnerPRL2024,luaces_PRB_2025,pangburn_PRB_2025,lehmannPRL2025,markov2026,Bonetti2026,Abanov2026,africani2026}.
Hitherto, this discussion has mainly focused on the paramagnetic Mott ground state.
Indeed, the naive expectation based on weak-coupling considerations is that GFZs would be absent in magnetically ordered phases. However, the question is far less trivial when the magnetic order emerges from a strong coupling Mott phase, whose spectral properties are very far from a static mean field~\cite{sangiovanniPRB2006,Reitner2025}.
Here, we investigate whether GFZs are present also below $T\rb{N}$ and to what extent they are responsible for the above-mentioned insensitivity of the gap of Mott AF to temperature.

The general aspects of this problem are sketched in \cref{fig:sketch} where we compare the spectral properties associated to the AF transition at weak and strong values of $U$ measured w.r.t. the characteristic kinetic energy $\propto\!t$ of the system.
For $U$$\ll$$t$, the metallic phase with negligible self-energy -- i.e. virtually infinite quasiparticle lifetime -- has spectral weight in the form of a continuum of poles of $\mat G(\vec{k},\omega)$ around the Fermi level ($\omega$=$0$ in the sketch).
Lowering $T$ below the ordering temperature $T\rb N$, one enters into a Slater-like AF phase with a spectral gap, as a consequence of the different (essentially) constant real part of the self-energies for opposite spins on the same sublattice~\cite{Slater1951,Vecchio2013}. The value of this constant is the staggered magnetization multiplied by $U$, namely the AF order parameter.
As shown in~\cite{sm}, a simple calculation of the Hartree-Fock Green's function in the AF state shows that the determinant of $\mat G(\vec k,\omega)$ written as a $2\!\x\!2$ matrix in the sublattice space never vanishes, despite the presence of a finite spectral gap in which the imaginary part of the trace of $\mat G(\vec{k},\omega)$ is zero. This feature is fully consistent with the expectation that in weak coupling or in static mean-field the physics is perturbative and no signature of Mottness, i.e. no Green's function zeros should appear.

\begin{figure}[ht]
    \centering
    \includegraphics[width=\columnwidth]{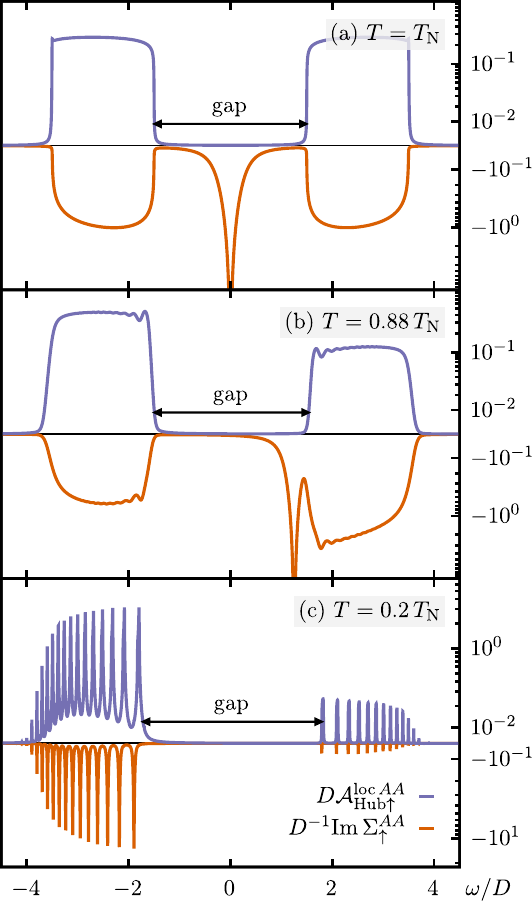}
    \caption{Temperature evolution of the imaginary part of the local self-energy, $\Im\!\Sigma^{AA}_\up$ (orange), and of the momentum-summed spectral function, $\mathcal A^{\text{loc}\,AA}\rb{Hub\up}$ (purple), of the Hubbard model at $U/D\!=\!5$, with $D\!=\!4t$ the half-bandwidth of the square lattice: (a) at the N\'eel temperature, $T\!=\!T\rb N$, (b) at $T\!=\!0.88 T\rb N$, inside the window $T\rb Z\!<\!T\!<\!T\rb N$ in which the in-gap GFZs survive, and (c) at $T\!=\!0.2T\rb N$. The corresponding values of the staggered magnetization are (a) $m\!=\!0$, (b) $m\!\approx\!0.571$, and (c) $m\!\approx\!0.9999$. The double arrows mark the gap size. The spectra are computed with 1000 continued-fraction planes and $1000\!\times\!1000$ $\vec k$-points, with a broadening $\eta/D\!=\!0.002$.}
    \label{fig:evolution}
\end{figure}

The situation is completely different if we start from a Mott insulator above $T\rb N$ (upper right corner of the sketch in \cref{fig:sketch}). Here, we have a singularity of $\Sigma(\omega)$ and hence a GFZ appears at $\omega=0$. By the emergence of AF order within this prototypical picture of the Mott insulator, the spectral function will continue to display a gap, but now self-energy and order-parameter effects are strongly intertwined.
Furthermore, the high-frequency regions of the spectral function acquire a characteristic spin-polaron modulation in the form of multiple peaks~\cite{Bulaevskii1968, KaneLeeRead1989, Martinez1991, sangiovanniPRB2006, Grusdt2018, Bohrdt2020, wohlfeld2021, Koepsell2021, lebert2023, BacqLabreuil2025, DaghoferPolarons2026, lenz2026}.
In this case, it is not easy to anticipate whether the Mott GFZ survives below the ordering temperature.

\begin{figure}[hb]
    \centering
    \includegraphics[width=\columnwidth]{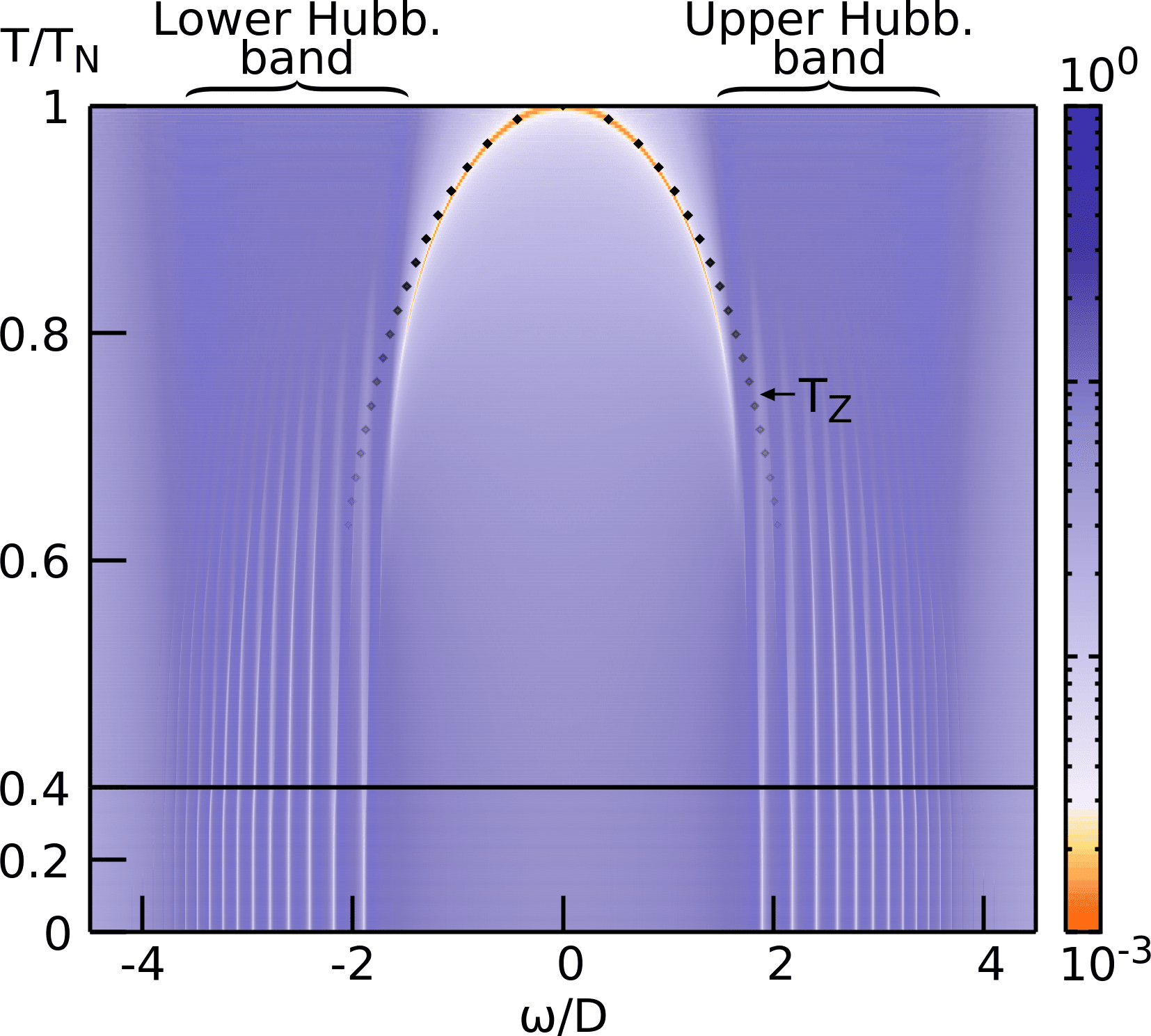}
    \caption{
    Temperature evolution of $\abs{\det\mat G\rb{Hub\up} (\Gamma, \omega+\iu\eta)}$, in units of $D^{-2}$, shown as a color map against frequency and rescaled temperature $T/T\rb N$, for $U/D\!=\!5$ and $\eta/D\!=\!10^{-6}$. The temperature axis is compressed below $0.4T\rb N$. The black dots, $\pm(U/2\!-\!J_*)m(T)$, with $J_*$ the super-exchange coupling, follow the innermost zero closely for high temperatures~\cite[\cref{S-sec:scaling}]{sm}. The zeros sit at the same frequencies for every $\vec k$~\cite[\cref{S-eq:detG_identity}]{sm}.}
\label{fig:detG_schema}
\end{figure}

The main result of this work is that upon lowering the temperature below $T\rb N$, GFZs do split on the frequency axis, see \cref{fig:evolution,fig:detG_schema}. For $T$$\lesssim$$T\rb N$, they remain inside the spectral gap region, down to an emerging temperature scale $0$$<$$T\rb Z$$<$$T\rb N$ at which they merge into the Hubbard bands.
While no in-gap GFZ is found upon further lowering $T$ below $T\rb Z$, they contribute to the high-frequency Hubbard bands, in between pairs of spin-polaron poles.

\noindent
{\it Approach on the real-frequency axis} --- We study the Mott phase of the half-filled Hubbard model on a bipartite square lattice at large $U$~\cite{Georges1993} with a local self-energy, as in the non-perturbative~\cite{Pelz2023} dynamical mean-field theory (DMFT)~\cite{Georges1996, Metzner1989, Georges1992}. Unlike weak-coupling descriptions such as the Slater AF picture, the strong-coupling regime is characterized by a self-energy $\Sigma(\omega)$ with a singular frequency dependence (see~\cref{fig:sketch} upper right corner), for which a real-frequency approach is ideal. In this regime, where double occupancies are strongly suppressed, we combine the exact solution of the single-hole dynamics in the $t$-$J$ model at zero and finite $T$~\cite{Vollhardt, Logan, Metzner1992} with the 1/$\omega$-frequency structure of the self-energy of a Mott insulator~\cite{Taranto2012, Wagner2023}.
Concretely, we start from the frequency-shifted exact solution of the finite-$T$ $t$-$J$ model with one hole at infinite coordination number, and combine its majority and minority components into a single-hole on-site \enquote{Hubbardized} Green's function containing both lower and upper Hubbard bands~\cite[\cref{S-eq:G_hubbardized}]{sm}.
From this, we extract the corresponding local self-energy $\Sigma_\sigma$ via
\begin{equation}
    \Sigma_\sigma(z) = z - \frac{1}{G_\sigma(z)},
    \label{eq:hubbardized_sigma}
\end{equation}
where $z=\omega+\iu\eta$ is the complex frequency.
This allows us to define, in the spirit of DMFT, an interacting momentum-dependent Green's function $G\rb{Hub \:\sigma}$ for the Hubbard model on the square lattice\footnote{Within single-site DMFT, the lattice enters only through the non-interacting density of states; we therefore expect a square-lattice self-consistency to modify quantitative details without altering the qualitative picture.}.
The Ansatz of \cref{eq:hubbardized_sigma} is supported by comparisons with the exact solution of the $t$-$J$ model on the Bethe lattice \cite{Vollhardt,Logan} and DMFT numerical calculations in the AF phase~\cite{sangiovanniPRB2006}~\cite[\cref{S-sec:atom,S-sec:bethe,S-sec:benchmark}]{sm}.
In the sublattice basis $(A,B)$, the resulting $2\!\x\!2$ matrix is obtained as
\begin{equation}
    \mat G\rb{Hub \up}(\vec k,z) \!=\!
    \left[
    z\mathbb 1
    \!+\! \begin{pmatrix} 0 \mspace{-4mu}&\mspace{-4mu} t_{\vec k} \\
    t_{\vec k}^* \mspace{-4mu}&\mspace{-4mu} 0 \end{pmatrix}
    \!-\! \begin{pmatrix} \Sigma_\up^{AA}(z) \mspace{-4mu}&\mspace{-4mu} 0 \\
    0 \mspace{-4mu}&\mspace{-4mu} \Sigma_\up^{BB}(z) \end{pmatrix}
    \right]^{-1} ,
    \label{eq:Ghub}
\end{equation}
where $\Sigma_\up^{AA}$ and $\Sigma_\up^{BB}$ correspond, respectively, to $\Sigma_\up$ and $\Sigma_\dw$ -- defined in \cref{eq:hubbardized_sigma} -- thanks to the symmetry of the antiferromagnetic state on a bipartite lattice. $-t_{\vec k}$ represents instead the $AB$ hopping between the two sublattices (see~\cite{sm} for further details).
From this, we extract via momentum summation the local spectral function $\mathcal A^{\text{loc}\:AA}\rb{Hub\up}$, which is plotted together with the self-energy from \cref{eq:hubbardized_sigma} in \cref{fig:evolution}.
For a detailed derivation of $G_\sigma(z)$ and of the underlying continued-fraction construction~\cite{Jaklic1994}, see~\cite{sm}.
Compared to real-frequency DMFT solvers based on strong-coupling diagrammatic expansions~\cite{Pruschke1989, Pruschke1993, Haule2001, Haule2006, StrandPRX, emanuelHugo, ecksteinQ, Geng2025}, on the numerical renormalization group~\cite{Bulla1998, StadlerPRB} or on configuration-interaction schemes~\cite{Haverkort2014, LuHaverkort2014, LuHaverkort2019},
the present approach is simpler and achieves a virtually arbitrary precision for the internal structure of the Hubbard bands on the real-axis, keeping at the same time the computational effort at a minimal level.

A close inspection of the three panels of \cref{fig:evolution} -- analyzing the figure from top to bottom -- shows how the main spectral features of $G\rb{Hub\up}^{\text{loc}\,AA}$ and $\Sigma_\up$ evolve as $T$ is lowered below $T\rb N$ down to zero through three characteristic stages.
First, right at $T\rb N$ -- panel~(a) -- the staggered magnetization $m$ is zero and the spectrum is symmetric. In this Mott-insulating state, the gap is opened by the divergence in $\Im\!\Sigma$ at $\omega$=$0$ (as in the top-right corner of \cref{fig:sketch}).

Slightly below $T\rb N$ -- panel~(b) -- the evolution can already be understood at the simple level of a magnetically polarized interacting atom. In that case the Hubbard bands have no dispersion. It is easy to realize (see~\cite{sm}) that a small value of the magnetization $m$=$n_{\up} \! - \! n_{\down}$ makes the negative-frequency $\delta$-like Hubbard band in the spectral function $-$Im$G_\up/\pi$ grow in weight w.r.t. the perfectly symmetric $m$=$0$ case~\cite[\cref{S-eq:atom_G}]{sm}. This implies that the low-frequency pole in $\Im\!\Sigma_\up$ has to move slightly to positive frequencies~\cite[\cref{S-eq:atom_sigma}]{sm}. As a result, the weight of $-\Im\Sigma_\up$ piles up at positive frequencies, driving a corresponding suppression of the $\up$-spectral function at $\omega$$>$$0$. This directly mirrors the increase in the $\up$-spin occupancy.

Moving with $T$ towards the zero-temperature limit shown in panel~(c), $m$ approaches the saturation value of $1$ and the spectral function becomes progressively more polarized.
The spectral weight for spin $\up$ lies almost completely at negative frequencies around $\omega$=$-\!U/2$. This necessitates a sizeable offset in the real-part of the self-energy. In other words, in this low-temperature regime, the driving mechanism for the gap opening becomes eventually a spin imbalance of $\Re\!\Sigma$ somewhat reminiscent of the Slater AF case.
On the other hand, to get the observed spin-polaron structure, a frequency-dependence of the imaginary-part of the self-energy is also necessary, namely a sharp peak of $\Im\!\Sigma_\up$ must appear in between each pair of poles of $\Im\!G_\up$.
This, in turn, explains why the weight of $-\Im\Sigma_\up$ at low $T$ inverts the trend observed close to $T\rb N$, namely it stockpiles at $\omega$$<$$0$, i.e. ``on the same side'' of $\Im\! G_\up$.

The evolution in the intermediate temperature region of \cref{fig:evolution}, i.e. upon moving slowly below $T\rb N$, carries the most interesting piece of information: upon crossing the boundary $T$=$T\rb N$ between paramagnetic and AF phase, i.e. from panel (a) to panel (b), the central peak of $\Im\!\Sigma(z)$ gradually moves towards the upper-band edge, as seen in panel (b) at $0.88T\rb N$, and eventually merges with the exponentially decaying tail of the band at a lower temperature $T\rb Z$$\approx$0.75$T\rb N$. Since GFZs are typically associated with divergences of the imaginary part of the self-energy, this hints at the intriguing possibility that in-gap GFZs of a Mott antiferromagnet may coexist with AF long-range order in some non-zero-measure interval of temperatures below $T\rb N$.

Since our approach is based on an analytical construction and gives us access to sharp spectral features on the real axis, we can directly test this expectation.
To this aim, since local propagators can display GFZs even without interaction~\cite{slagerPRB92, pangburnPRB_local, proceedingVarenna}, we distinguish interaction-induced zeros from zeros arising through momentum averaging by examining the determinant of the full momentum-resolved Green's function. We therefore plot $\det \mat G\rb{Hub\up}(\vec k$=$\Gamma,z)$ as an intensity map in the whole range of $T$ in \cref{fig:detG_schema}.
We start by noting the presence of the Hubbard bands as vertical darker-color wide stripes in the frequency window $2$ $\lesssim$ $\omega/D$ $\lesssim$ $4$ and at mirrored negative frequencies. Close to $T\rb N$ (topmost part of the figure) they have a relatively uniform color with somewhat more pronounced edges -- see also \cref{fig:evolution}(a) -- while at low temperatures (bottom part of the figure) they acquire the ``comb''-like structure of the spin-polarons -- see also \cref{fig:evolution}(c)~\footnote{
At the value of $U$ we are considering, the gap remains open also for $T$$>$$T\rb N$ (paramagnetic Mott insulator) and this does not depend on the particular momentum at which we evaluate $\det \mat{G}\rb{Hub\up}(\vec{k}, z)$.
}.

The central result of our work is that the in-gap GFZ of the paramagnetic Mott phase at $T/T\rb N$=1 (top of \cref{fig:detG_schema}) is not immediately washed out by the onset of a finite magnetization. Rather, it splits into two GFZs that remain \emph{inside} the gap for a finite range of temperatures, down to $T\rb Z$ (marked by the horizontal arrow), where they merge with the band edge (see \cite[\cref{S-sec:gfz_tz}]{sm} for a detailed description of the quantitative criterion for determining $T\rb Z$)\footnote{In our construction, temperature enters through the staggered magnetization $m(T)$, which sets both the thermal occupations of the two spin species, $p_\sigma=(1\pm m)/2$, and the string potential felt by the hole. This is exact for the $t$-$J$ model at $Z\to\infty$, but not for the Hubbard model on the square lattice, where fluctuations of the local exchange field and spin dynamics would further broaden the singularities of the self-energy~\cite[\cref{S-sec:approximations}]{sm}; the value of $T\rb Z$ is affected only once this broadening becomes comparable to the decay length of the exponential band tails}~\cite[\cref{S-sec:gfz_tz}]{sm}.
The existence of a finite $T\rb Z$$<$$T\rb N$ is dictated by the strong coupling nature of the Mott antiferromagnet: its spectral gap stays finite and of order $U$ not only in the ordered phase but also above the N\'eel temperature when the staggered magnetization $m$ is zero. This is the very essence of the AF long-range order at large $U$, as opposed to a Slater case where the gap closes when $m$ goes to 0 at $T$=$T\rb N$ \cite{Vecchio2013}.
Hence, at large $U$, while GFZs exist at $T$=$0$ only \emph{within} the spin-polaron bands (one between each pair of consecutive spin-polaron poles~\cite{sm}), they necessarily have to move \emph{inside} the gap region upon increasing temperature and eventually collapse to $\omega$=$0$ at $T$=$T\rb N$ in order to prop up the spectral gap of the paramagnetic Mott insulator. This implies the emergence of a finite temperature scale separating intra-spin-polaron-band GFZs from in-gap GFZs for $T\rb Z$$<$$T$$<$$T\rb N$~\footnote{In the atomic limit, without hopping, the zero sits at $\omega$=$mU/2$ and reaches the Hubbard band only at $m$=1, so that $T\rb Z$$\to$0. Any finite hopping gives the Hubbard bands a finite width and makes $T\rb Z$ finite. Accordingly, $T\rb Z/T\rb N$ decreases upon increasing $U$~\cite[\cref{S-sec:gfz_tz}]{sm}.}.
Self-energy poles in a temperature window below the ordering transition have been reported in DMFT for the superconducting phase of the strongly attractive Hubbard model~\cite{Sakai2015}.

In summary, we have found GFZs in an antiferromagnetic solution of the Hubbard model at large $U$. We have traced these zeros back to the GFZ of the Mott paramagnetic solution, which, however, at temperatures below $T\rb N$ is no longer stable and is replaced by N\'eel order.
In fact, for any finite value of the electronic bandwidth, a finite temperature scale, $T\rb Z$, has to exist and is smaller than $T\rb N$, i.e. GFZs move inside the Mott gap in the whole temperature region above $T\rb Z$ but below $T\rb N$. Since a static self-energy cannot produce GFZs~\cite{sm}, their presence above $T\rb Z$ signals that there, the gap is still controlled by the singular part of $\Sigma$. This answers the question raised at the beginning: as $m$ decreases upon raising $T$ towards $T\rb N$, the singular part of $\Sigma$ takes over from the spin splitting of $\Re\Sigma$, which would instead not be associated with GFZs.

The GFZs have been shown to be intrinsically connected to the emergence of spinons~\cite{WagnerPRL2024,FabrizioPRB2022,FabrizioPRL2023}. Therefore, tracking these zeros for $T\rb Z$ $<$ $T$ $<$ $T\rb N$ can be particularly interesting for systems in which fractionalization survives at finite temperature, such as the 3D toric code, whose deconfined phase persists up to a finite-temperature transition \cite{Castelnovo2008,savaryRepProgPhys}, or in which it shows up at finite frequency in materials that develop magnetic long-range order~\cite{Scheie2024NatPhys,Scheie2024PRB}.
Regarding a possible spin splitting of GFZs, it might be interesting to investigate their occurrence in correlated altermagnetic phases, where the electronic spectrum is also reshaped~\cite{DelReAltermagnets2025,DaghoferPolarons2026,LanziniPolarons2026}.

Our results may also be relevant for resonant inelastic X-ray scattering measurements on hole-doped cuprates, which report a broad continuum of high-energy magnetic excitations~\cite{RobartsPRB}. These excitations have been described in terms of damped paramagnons~\cite{LeTacon2011,Dean2013,lebert2023} and recently also as finite-temperature spinons~\cite{BonettiPNAS,SachdevPhysicaC}.
Another experimental platform where GFZs are expected to be relevant across long-range order phases is twisted bilayer graphene (TBG)~\cite{cao2018,Bistritzer2011,zondiner2020,wong2020}. There, the coupling of heavy-fermion-like electrons to itinerant topological bands is expected to leave characteristic signatures of GFZs on the dispersive bands, amenable to detection via STM~\cite{carl-preprint}. The tunability in temperature and filling makes TBG an ideal platform to probe these features close to symmetry-breaking transitions.
Dealing explicitly with strongly anisotropic or quasi-two-dimensional systems is going to require future extensions of our formalism to include non-local self-energies beyond DMFT \cite{fratinoPRB95,fratinoPRB96,fedorPRRes,hirschmeierPRB92,pakiPRB99,yuPRB107,rohringerRMP,thomasPRL119,garioudPRL132,delre2025,DelReToschi2021,Geffroy2019,Niyazi2021,maryPRL132,tagliente2026,pasqua2026}.

\begin{acknowledgments}
F.V.S., C.L., L.D.R., and G.S. acknowledge financial support by the Deutsche Forschungsgemeinschaft (DFG, German Research Foundation) under Germany's Excellence Strategy through the W\"urzburg-Dresden Cluster of Excellence on Complexity, Topology and Dynamics in Quantum Matter -- ctd.qmat (EXC 2147, project-id 390858490). L.C. acknowledges support from the Cluster of Excellence CUI: Advanced Imaging of Matter (EXC 2056, project-id No.~390715994) and SPP 2244 (WE 5342/5-1, project-id No.~422707584). A.T. and G.S. acknowledge financial support through the project with grant doi: 10.55776/I5487 by the Austrian Science Fund (FWF) and project Nr.~468199700 by the DFG, respectively, as well as the project with grant doi: 10.55776/I5868 (P1), 10.55776/KIN256372 by the FWF, and project P5 of the FOR 5249 [QUAST] by the DFG Nr.~449872909.
\end{acknowledgments}

\bibliographystyle{apsrev4-2}
\bibliography{biblio}

\end{document}

\title{Supplemental Material for Fate of the Green's function zeros in Mott antiferromagnets}

\author{Francesco~Valerio~Servilio}
\affiliation{Institut f{\"u}r Theoretische Physik und Astrophysik and W{\"u}rzburg-Dresden Cluster of Excellence ctd.qmat, Universit{\"a}t W{\"u}rzburg, 97074 W{\"u}rzburg, Germany}

\author{Carl Lehmann}
\affiliation{Institut f{\"u}r Theoretische Physik und Astrophysik and W{\"u}rzburg-Dresden Cluster of Excellence ctd.qmat, Universit{\"a}t W{\"u}rzburg, 97074 W{\"u}rzburg, Germany}

\author{Lorenzo~Del~Re}
\affiliation{Institut f{\"u}r Theoretische Physik und Astrophysik and W{\"u}rzburg-Dresden Cluster of Excellence ctd.qmat, Universit{\"a}t W{\"u}rzburg, 97074 W{\"u}rzburg, Germany}

\author{Lorenzo~Crippa}
\affiliation{I. Institute of Theoretical Physics, Universit{\"a}t Hamburg, Notkestra{\ss}e 9-11, 22607 Hamburg, Germany}

\author{Alessandro~Toschi}
\affiliation{Institute of Solid State Physics, TU Wien, 1040 Vienna, Austria}

\author{Giorgio~Sangiovanni}
\affiliation{Institut f{\"u}r Theoretische Physik und Astrophysik and W{\"u}rzburg-Dresden Cluster of Excellence ctd.qmat, Universit{\"a}t W{\"u}rzburg, 97074 W{\"u}rzburg, Germany}

\date{\today}

\maketitle

\setcounter{equation}{0}
\setcounter{figure}{0}
\setcounter{table}{0}
\renewcommand{\theequation}{S\arabic{equation}}
\renewcommand{\thefigure}{S\arabic{figure}}
\renewcommand{\thetable}{S\arabic{table}}

\section*{Model and Lattice Geometry}
\begin{figure}[h!]
    \centering
    \includegraphics[height=0.2\textwidth]{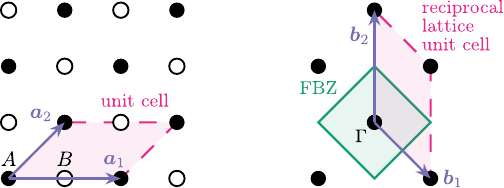}
    \caption{Left: direct lattice in the N\'eel state, with filled (open) circles for the $A$ ($B$) sites, carrying spin $\up$ ($\dw$). With the doubling of the unit cell of the Bravais lattice (BL), the primitive vectors become $\vec a_1=(2,0)$ and $\vec a_2=(1,1)$, and the two sites of the magnetic unit cell (magenta) are $A=(0,0)$ and $B=(1,0)$ (lattice parameter $a=1$). Right: the corresponding reciprocal lattice (RL), generated by $\vec b_1=(\pi,-\pi)$ and $\vec b_2=(0,2\pi)$. The first Brillouin zone (FBZ, green) is a square rotated by $45^\circ$, with corners at $(\pm\pi,0)$ and $(0,\pm\pi)$. Sampling the FBZ is equivalent to sampling the RL unit cell (magenta dashed parallelogram), since the two are related by RL translations.}
    \label{fig:lattice_structure}
\end{figure}

We consider the antiferromagnetic (AF) solution of a bipartite Hubbard model on a two-dimensional square lattice at half-filling. To account for the AF order, we use the standard magnetic unit cell, with two inequivalent sites, $A$ at $(0,0)$ and $B$ at $(1,0)$ (setting the lattice parameter $a=1$). This choice doubles the real-space unit cell and, correspondingly, halves the Brillouin zone, as shown in~\cref{fig:lattice_structure}.

The Hamiltonian is the standard Hubbard model with nearest-neighbor hopping $t$ and on-site Coulomb repulsion $U$:
\begin{equation}
    H = -t \sum_{\langle i,j \rangle, \sigma} \left( c_{i\sigma}^\dagger c_{j\sigma} + \text{h.c.} \right) + U \sum_{i} n_{i\up} n_{i\dw},
\end{equation}
where $c_{i\sigma}^\dagger$ ($c_{i\sigma}$) creates (annihilates) an electron with spin $\sigma$ at site $i$, and $n_{i\sigma} = c_{i\sigma}^\dagger c_{i\sigma}$ is the spin-resolved number operator. We use the half-bandwidth of the non-interacting square lattice, $D=4t$, as the unit of energy.

The resulting local Green's function and self-energy are, in principle, $4 \times 4$ matrices in the combined sublattice ($A, B$) and spin ($\up, \dw$) space. However, due to the antiferromagnetic symmetry for a bipartite lattice, single-site quantities on site $B$ are related to those on site $A$ by swapping the spin indices:
\begin{equation}
    \Sigma^A_{\up}(z) = \Sigma^B_{\dw}(z) \equiv \Sigma_\up(z) \quad\text{and}\quad \Sigma^A_{\dw}(z) = \Sigma^B_{\up}(z) \equiv \Sigma_\dw(z).
    \label{eq:afm_symmetry}
\end{equation}
For local single-site quantities, we will implicitly fix the sublattice index to $A$ and denote the components simply by their spin label, $\Sigma_\up$ and $\Sigma_\dw$.

\section{The Continued Fraction Solution}
Since the Hubbard model cannot be solved analytically in two dimensions, we employ an approximation scheme based on the strong-coupling limit ($U \gg t$), where the physics at half-filling is well described by the $t$-$J$ model. Specifically, we use the numerically exact solution of the $t$-$J$ model in the limit of infinite coordination number ($Z \to \infty$). In this approximation the system develops antiferromagnetic order at low temperatures, breaking the spin symmetry ($G_\up \neq G_\dw$), and the local dynamics are governed by the Stumpf-Logan function~\cite{Logan}.
To describe the upper and lower Hubbard bands, we shift the Stumpf-Logan hole function~\cite[Eq. 2.20]{Logan} so that it is centered at $\pm U/2$, i.e., at the energy of adding an electron to (removing one from) a singly occupied site, measured from the chemical potential $\mu=U/2$ of the particle-hole symmetric half-filled Hubbard model, and we exploit the symmetry between electron and hole dynamics at half-filling. A similar shift of the $t$-$J$ spin-polaron spectrum by (a screened) $U/2$ was used in~\cite{BacqLabreuil2025} to compare it with photoemission spectra of a cuprate parent compound. The resulting single-band Green's functions, $G\rb{hole,\pm}(z)$, satisfy the recursive relations
\begin{equation}
    G\rb{hole,+}(z) = \left[ z - \frac{U}{2} - t_*^2 \Big( p_\up G\rb{hole,+}\left(z - \omega\rb p\right) + p_\dw G\rb{hole,+}\left(z + \omega\rb p\right) \Big) \right]^{-1}
    \label{eq:GHole+}
\end{equation}
and
\begin{equation}
    G\rb{hole,-}(z) = \left[ z + \frac{U}{2} - t_*^2 \Big( p_\up G\rb{hole,-}\left(z + \omega\rb p\right) + p_\dw G\rb{hole,-}\left(z - \omega\rb p\right) \Big) \right]^{-1}.
    \label{eq:GHole-}
\end{equation}
Iterating~\cref{eq:GHole+,eq:GHole-} generates a continued fraction, whose successive levels we call \enquote{planes}: the $n$-th plane describes the hole after it has moved $n$ sites away from its initial position.
Here $z=\omega+\iu\eta$ is the complex frequency, with $\eta>0$ a small broadening, and $t_*$ is the energy scale of the hopping in the infinite-coordination limit. For $Z\to\infty$ the nearest-neighbor hopping has to vanish as $t=t_*/\sqrt{Z}$, with $t_*$ kept fixed, so that the kinetic energy stays finite~\cite{Metzner1989}. In this limit only retraceable paths restore the N\'eel background (see~\cref{sec:approximations}), so that the motion of the hole no longer depends on the lattice geometry and coincides with that on a Bethe lattice with infinite coordination, whose non-interacting density of states is a semicircle of half-bandwidth $2t_*$.
To compare with the square lattice we fix $t_*$ by the same relation at $Z=4$, $t_*=\sqrt{Z}\,t=2t$, so that the two problems have the same half-bandwidth, $D=2t_*=4t$.
Temperature enters~\cref{eq:GHole+,eq:GHole-} through $\omega\rb p(T)=J_*m(T)/2$, with $J_*=4t_*^2/U$ the super-exchange coupling and $m$ the staggered magnetization, and through the spin probabilities $p_{\up,\dw}=(1\pm m)/2$. The magnetization follows from the mean-field condition $m=\tanh[J_*m/(4T)]$, which gives $T\rb N=J_*/4$. The scale $\omega\rb p(T)$ represents the reduction of the potential barrier seen by the hole: as it hops through the lattice, the hole must break AF bonds (four per site on the square lattice), but thermal fluctuations may have already broken, on average, some of these bonds, lowering the effective potential; $p_\sigma$, in turn, gives the statistical weight of each spin configuration in the presence of AF order. At this stage, however, each equation still describes a single, isolated band, and this temperature dependence does not mix the two.

Note that, in~\cref{eq:GHole+,eq:GHole-}, the scale $U$ does not appear as a spectral gap, but only via the super-exchange coupling $J_*$. Therefore, in order to introduce a Hubbard gap in our approach, we construct a weighted average for each spin component as
\begin{equation}
    G_\up(z) = p_\dw G\rb{hole,+}(z) + p_\up G\rb{hole,-}(z) \quad\text{and}\quad
    G_\dw(z) = p_\up G\rb{hole,+}(z) + p_\dw G\rb{hole,-}(z).
    \label{eq:G_hubbardized}
\end{equation}
We refer to this temperature-dependent mixing of $G\rb{hole,+}$ and $G\rb{hole,-}$ as the \enquote{Hubbardization} procedure.
Note that, since at $T=0$ the solution is fully polarized ($p_\down|_{T=0}=0$ and $p_\up|_{T=0}=1$), this step does not create any spectral weight on the minority-spin side of the frequency axis. At any finite temperature, however small, instead, both $G_\up$ and $G_\down$ of~\cref{eq:G_hubbardized} have weight at $\omega<0$ \textit{and} at $\omega>0$.

\section{Construction of the Hubbard Green's Function}
\label{sec:construction}
In order to return to the square lattice Hubbard model description, we extract the local self-energy from the \enquote{Hubbardized} finite-temperature $Z\to\infty$ $t$-$J$ solution~\cref{eq:G_hubbardized}, defining the self-energy components for the $\up$ and $\dw$ spin sectors as
\begin{equation}
    \Sigma_\up(z) = z - \frac{1}{G_{\up}(z)} \quad\text{and}\quad
    \Sigma_\dw(z) = z - \frac{1}{G_{\dw}(z)}.
    \label{eq:hubbardized_sigma}
\end{equation}
These self-energies capture the local correlation effects induced by the strong Coulomb interaction $U$, and, by virtue of the correspondence between the $t$-$J$ and Hubbard models at strong coupling and half-filling, we take~\cref{eq:hubbardized_sigma} as an Ansatz for the self-energy of the square lattice Hubbard model we wish to study. This choice is supported by the comparison with the polarized Hubbard atom, with the Hubbard model on the Bethe lattice, and with dynamical mean-field theory (DMFT) calculations, presented in the last three sections.

To obtain the Green's function matrix for the two-dimensional Hubbard model at half-filling, $\mat G\rb{Hub}(\vec{k}, z)$, we introduce the hopping matrix appropriate to this geometry and insert $\Sigma_\sigma(z)$ from~\cref{eq:hubbardized_sigma} into the Dyson equation.
Because the hopping matrix $\mat H_t(\vec{k})$ is diagonal in spin but off-diagonal in the sublattice index (i.e., non-local), while the local self-energy is diagonal in sublattice space, the full $4\times4$ problem decouples into two independent $2\times2$ blocks, one for each spin projection.

Fixing $\sigma = \up$, the lattice Green's function $\mat G_{\rm{Hub}\up}(\vec{k}, z)$ can be written in the sublattice basis $(A,B)$, where the self-energy matrix is $\mat\Sigma_\up(z) = \text{diag}(\Sigma_{\up}^{AA}(z), \Sigma_{\up}^{BB}(z))$.
Using the Dyson equation, the lattice Green's function in the sublattice basis reads
\begin{equation}
\begin{split}
    \mat G_{\rm{Hub}\up}(\vec{k},z) & = \left[ z \mathbb1_{2\times2} - \mat H_t(\vec k) - \mat\Sigma_\up(z) \right]^{-1} \\
    & = \left[
    \begin{pmatrix} z & 0 \\ 0 & z \end{pmatrix}
    + \begin{pmatrix} 0 & t_{\vec k} \\ t_{\vec k}^* & 0 \end{pmatrix}
    - \begin{pmatrix} \Sigma_\up^{AA}(z) & 0 \\ 0 & \Sigma_\up^{BB}(z) \end{pmatrix}
    \right]^{-1} \\
    & = \left[
    \begin{pmatrix} z & 0 \\ 0 & z \end{pmatrix}
    + \begin{pmatrix} 0 & t_{\vec k} \\ t_{\vec k}^* & 0 \end{pmatrix}
    - \begin{pmatrix} \Sigma_\up(z) & 0 \\ 0 & \Sigma_\dw(z) \end{pmatrix}
    \right]^{-1},
    \label{eq:Ghub}
\end{split}
\end{equation}
where we have used the symmetry in~\cref{eq:afm_symmetry}, with $\Sigma_\sigma$ the \enquote{Hubbardized} $t$-$J$ self-energy of~\cref{eq:hubbardized_sigma}. The hopping from an $A$ site to its four $B$ neighbors gives $[\mat H_t(\vec k)]^{AB}=-t_{\vec k}$, with
\begin{equation}
    t_{\vec k} = t\left(1 + \eu^{-2\iu k_x} + 2\,\eu^{-\iu k_x}\cos k_y\right) = 2t\,\eu^{-\iu k_x}\left(\cos k_x + \cos k_y\right).
    \label{eq:tk}
\end{equation}
Its modulus, $\abs{t_{\vec k}}=2t\abs{\cos k_x+\cos k_y}$, is the familiar square-lattice dispersion, while the phase depends only on the choice of the magnetic unit cell and drops out of all the quantities discussed here.
This construction gives us direct access to the Hubbard Green's function on the real frequency axis, without resorting to analytic continuation.

It is immediate to realize that, even in the fully polarized $T=0$ case, our construction of the lattice Green's function~\cref{eq:Ghub} generates spectral weight on both Hubbard bands because of the combination of $\Sigma_\up$ and $\Sigma_\down$ in the matrix structure.
This is easily shown in a minimal example: truncating the $T=0$ Hubbard Green's function continued fraction at a single plane, i.e., neglecting the motion of the hole, the self-energy takes the value $+U/2$ on one sublattice and $-U/2$ on the other. Inserting this into~\cref{eq:Ghub} and inverting, the denominator of $\mat G_{\rm{Hub}\up}$ generates two poles, which we separate into a sum to make apparent the weight of each Hubbard band:
\begin{equation}
\begin{split}
    \left. \mat G_{\rm{Hub}\up} (\vec{k},z) \right|_{T=0,\,1\, \rm{plane}}
    &= \begin{pmatrix}
    z + \frac{U}{2} & t_{\vec k} \\
    t_{\vec k}^* & z - \frac{U}{2}
    \end{pmatrix}^{-1} \\
    &= \frac{1}{z^2 - \frac{U^2}{4} - \abs{t_{\vec k}}^2}
    \begin{pmatrix}
    z - \frac{U}{2} & - t_{\vec k} \\
    - t_{\vec k}^* & z + \frac{U}{2}
    \end{pmatrix} \\
    &= \frac1{2E_{\vec k}} \left[
    \frac{1}{z-E_{\vec k}}
    - \frac{1}{z+E_{\vec k}}
    \right]
    \begin{pmatrix}
    z - \frac{U}{2} & - t_{\vec k} \\
    - t_{\vec k}^* & z + \frac{U}{2}
    \end{pmatrix},
\end{split}
\label{eq:Ghub_1plane}
\end{equation}
with $E_{\vec k}\equiv\sqrt{\frac{U^2}{4} + \abs{t_{\vec k}}^2}$.
Analyzing the first diagonal element, $G_{\rm{Hub}\up}^{AA}$, we find two poles at $z=\pm E_{\vec k}$, with residues $(E_{\vec k}\mp U/2)/(2E_{\vec k})$. Leaving aside the common prefactor $1/(2E_{\vec k})$, the two numerators scale for $U\gg t$ as $\abs{t_{\vec k}}^2/U$ and $U$, respectively: the pole at $z=E_{\vec k}$ is strongly suppressed (though never exactly zero), while the one at $z=-E_{\vec k}$ carries most of the spectral weight.
The opposite pattern holds for the second diagonal element, $G_{\rm{Hub}\up}^{BB}$, by the same argument with the two poles interchanged.
The same mechanism is at work for the full continued fraction: at $T=0$ the local function $G_\up$ of~\cref{eq:G_hubbardized} has no weight in the upper Hubbard band, and the small spin-polaron weight found there in $\mat G_{\rm{Hub}\up}$ comes entirely from the matrix structure of~\cref{eq:Ghub}.

This single-plane example is also the simplest case of a gap that is not accompanied by a Green's function zero (GFZ). Its self-energy is static, and it coincides with the Hartree-Fock self-energy of the Slater antiferromagnet~\cite{Slater1951} at full polarization: for a general staggered magnetization $m$, the Hartree-Fock Green's function has the same form as~\cref{eq:Ghub_1plane}, with $U/2$ replaced by $\Delta=Um/2$. Inside the gap, the imaginary part of every element of $\mat G\rb{Hub\up}$, and hence of its trace, vanishes. Nevertheless, the determinant,
\begin{equation}
    \det \mat G^{\rm HF}_{\rm{Hub}\up}(\vec k,z) = \frac{1}{z^2 - \Delta^2 - \abs{t_{\vec k}}^2},
    \label{eq:detG_HF}
\end{equation}
never vanishes. This is a general property of static self-energies: $\det\mat G = 1/\det\mat G^{-1}$ can only vanish where an element of $\mat G^{-1}$ diverges, which requires a singular frequency dependence of $\Sigma$. The Slater gap is therefore not accompanied by any GFZ.

\section{Definition of Green's Function Zeros and of \texorpdfstring{$T\rb Z$}{T_Z}}
\label{sec:gfz_tz}
At $T\rb N$ the in-gap zero sits at $\omega=0$, in the middle of the Mott gap that separates the two Hubbard bands. As discussed in the main text, below $T\rb N$ the finite magnetization moves the zero to finite frequency, towards the upper Hubbard band on the positive-frequency side. We denote its position by $\omega_0$, the frequency at which $\Re\det\mat G\rb{Hub\up}$ vanishes, and the position of the innermost spin-polaron peak of the upper Hubbard band by $\omega\rb{pk}$. The question is then how close to the band the zero can get, upon lowering the temperature, before we stop considering it separated from the spectral continuum. The crucial point is that the Hubbard bands generated by the exact $Z\to\infty$ $t$-$J$ self-energy decay exponentially, for a reason that we explain below. The zero therefore always sits on this exponential tail, and the decay length of the tail provides a natural frequency scale against which the distance between $\omega_0$ and $\omega\rb{pk}$ can be measured. As long as $\omega_0$ is sufficiently far from $\omega\rb{pk}$ on this scale, $\abs{\det\mat G\rb{Hub\up}}$ shows a deep and sharp dip, clearly separated from the band, and we call it a GFZ. The idea is close in spirit to the Rayleigh criterion in optics, according to which two nearby spectral lines can be resolved as long as their separation exceeds their width, so that the intensity drops appreciably between them. Here, however, the two features to be resolved are not two peaks, but a dip, the zero, and a peak, the innermost peak of the adjacent band.

\begin{figure}[t]
    \centering
    \includegraphics[width=.9\textwidth]{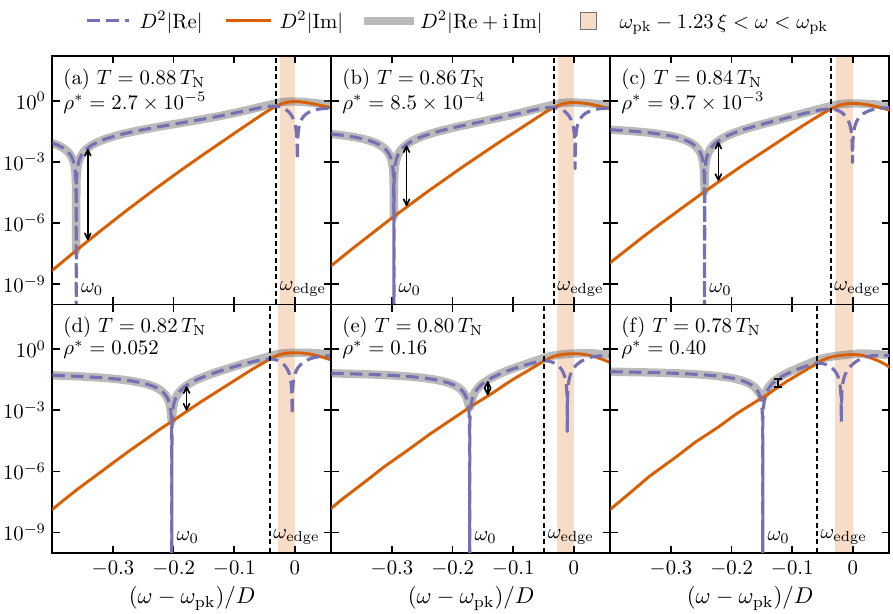}
    \caption{Real part (dashed purple), imaginary part (orange) and modulus (thick gray) of $\det\mat G\rb{Hub\up}(\Gamma,\omega+\iu0^+)$, in units of $D^{-2}$, around the in-gap zero $\omega_0$, at six temperatures between $T\rb N$ and $T\rb Z=0.75\,T\rb N$. The frequency is measured from $\omega\rb{pk}$, the first maximum of $\abs{\Im\det\mat G}$ above $\omega_0$, so that the band stays in place while the zero moves. The shaded region is $\omega\rb{pk}-1.23\,\xi<\omega<\omega\rb{pk}$, where a peak with exponential tails of width $\xi$ has $\abs{\Im}>\abs{\Re}$, with $\xi$ from an exponential fit of $\abs{\Im\det\mat G}$ between $\omega_0$ and the band; the dashed vertical line marks $\omega\rb{edge}$, where $\rho=1$ on the flank of the peak; the arrow gives $\rho^*$, the minimum of $\rho=\abs{\Im\det\mat G}/\abs{\Re\det\mat G}$ between $\omega_0$ and $\omega\rb{edge}$. $U/D=5$, 1000 continued-fraction planes.}
    \label{fig:rho_criterion}
\end{figure}

\Cref{fig:rho_criterion} illustrates this at six temperatures below $T\rb N$, with frequencies measured from $\omega\rb{pk}$. Between $\omega_0$ and $\omega\rb{pk}$, the tail of the band, given by the imaginary part of the determinant (orange line), is a straight line on the logarithmic scale: the spectral weight decays exponentially in the gap, with a characteristic frequency scale $\xi\approx0.02\,D$ that is almost constant in temperature. On this scale, the flank of the peak occupies a region of width of order $\xi$ below $\omega\rb{pk}$, shaded in light orange, whose precise width is discussed below. Whether or not we consider $\omega_0$ as a GFZ is then a matter of how far it lies from this region.

Slightly below $T\rb N$, $\omega_0$ is very far from the band on this scale: at $0.88\,T\rb N$, panel~(a), it lies about $18\,\xi$ away from the peak, and therefore the exponential tail only cuts off the very bottom of the dip of $\abs{\det\mat G}$ (gray), precisely at $\omega_0$. As the temperature decreases, panels~(b) to~(f), $\omega_0$ moves to the right, towards $\omega\rb{pk}$, and climbs the tail, which keeps its exponential shape, so that the dip becomes shallower. The fate of the zero is therefore decided by the distance between $\omega_0$ and $\omega\rb{pk}$ in units of $\xi$. We do not show lower temperatures, where the dip and the peak can no longer be told apart on the plot. In the spirit of the Rayleigh criterion, we can therefore take $\xi$ as the minimum distance at which the zero can still be resolved from the peak: $\omega_0$ is a GFZ as long as it lies more than $\xi$ away from $\omega\rb{pk}$, i.e., roughly outside the shaded region, and it stops being one when it gets closer to the band.

The exponential form of the tail has a simple origin. The hole can reach energies below the band edge only along paths in which it meets minority spins. Each such encounter lowers its energy by $\omega\rb p$ and multiplies the weight of the path by a small factor $q$, proportional to $p_\dw t_*^2$, which depends only weakly on the energy. Reaching a distance $\delta\omega$ below the band edge requires about $n\approx\delta\omega/\omega\rb p$ such encounters, so that the weight is a product of $n$ similar factors, $q^n=\eu^{-\delta\omega/\xi}$ with $\xi\approx\omega\rb p/\ln(1/q)$: a geometric progression in the number of encounters is an exponential in frequency. The slow energy dependence of $q$ only adds small logarithmic corrections to the decay rate. The same mechanism broadens each spin-polaron peak, which can therefore be modeled simply by a hyperbolic secant, with exponential tails of characteristic length $\xi$. In a single-sech-peak model, the real and imaginary parts are equal at a distance $1.23\,\xi$ from the center of the peak, roughly at half height, and the imaginary part is the larger of the two within this distance; this sets the width of the shaded region in~\cref{fig:rho_criterion}.

This visual criterion can be made more rigorous by comparing the imaginary and the real part of the determinant through the ratio
\begin{equation}
    \rho(\omega)=\frac{\abs{\Im\det\mat G\rb{Hub\up}(\Gamma,\omega+\iu0^+)}}{\abs{\Re\det\mat G\rb{Hub\up}(\Gamma,\omega+\iu0^+)}} .
    \label{eq:rho}
\end{equation}
Close to $\omega_0$ the real part vanishes, so that $\rho>1$ in a narrow region around the zero. Close to $\omega\rb{pk}$ the imaginary part takes over, and $\rho>1$ again between $\omega\rb{edge}$, namely the frequency at which $\rho=1$ on the flank of the peak (dashed lines in~\cref{fig:rho_criterion}), and $\omega\rb{pk}$.
The band edge $\omega\rb{edge}$ is thus the counterpart of the lower boundary of the shaded region, obtained directly from the data rather than from the sech model. In between, $\rho$ has a minimum $\rho^*$, marked by the arrows. As long as $\rho^*<1$, there is a frequency window between the dip and the peak in which the real part of the determinant lies above the imaginary one, and the dip and the peak are separated. If $\rho^*>1$, instead, the imaginary part lies above the real part all the way from $\omega_0$ to $\omega\rb{pk}$, and the dip has merged with the peak. As the temperature decreases, the arrows become shorter, but $\rho^*$ stays below $1$ in all panels. We therefore call $\omega_0$ a GFZ as long as $\rho^*<1$, and define $T\rb Z$ by $\rho^*(T\rb Z)=1$, which gives $T\rb Z=0.75\,T\rb N$. In practice, we compute $\rho^*$ on a temperature grid with step $0.01\,T\rb N$, minimizing $\rho$ numerically between $\omega_0$ and the band, and then solve $\rho^*(T)=1$ with a root finder (Brent's method) between the two grid points that bracket it.
In the figure, $\omega_0$ and $\omega\rb{edge}$ move towards each other as the temperature decreases, and $T\rb Z$ is the temperature at which they merge.
In short, the zero is resolved as long as, somewhere between $\omega_0$ and the band edge, the real part of the determinant still wins over the imaginary one.

The condition $\rho^*=1$ requires neither a fit of $\xi$ nor a model for the shape of the peaks. Nevertheless, the visual criterion with minimum distance $\xi$ gives a comparable, somewhat lower value for $T\rb Z$, see below. The value of $T\rb Z$ is not sensitive to the precise threshold either: replacing $\rho^*=1$ by $\rho^*=1/2$ or $\rho^*=2$ gives $T\rb Z=0.78\,T\rb N$ and $0.73\,T\rb N$, respectively. Finally, neither criterion depends on the broadening used to plot the spectra. Since the continued fraction gives $G_\sigma$ directly on the real axis, we evaluate $\rho$ at $\eta=0^+$; a finite broadening would shift $T\rb Z$ only once $\eta$ becomes comparable to $\xi$ ($T\rb Z$ is still $0.75\,T\rb N$ at $\eta/D=10^{-3}$), and $\rho^*$ is converged in the number of continued-fraction planes.

The same analysis can be repeated at stronger coupling, keeping $t_*$ fixed. At $U/D=7.5$ the criterion $\rho^*=1$ gives $T\rb Z=0.63\,T\rb N$. At $U/D=10$ and $15$ the in-gap zero is even more robust: $\rho^*$ stays below $1$ until the zero reaches the band, i.e., it is never washed out by the tail before entering the spin-polaron structure, because the decay length of the tails, set by the string potential $\omega\rb p\propto J_*$, decreases with $U$, from $\xi\approx0.022\,D$ at $U/D=5$ to $0.007\,D$ at $U/D=15$. The temperature at which the zero reaches the band can then be estimated with the visual criterion, i.e., from the distance between $\omega_0$ and $\omega\rb{pk}$ in units of $\xi$, which gives $T\rb Z\approx0.67$, $0.59$, $0.55$, and $0.50\,T\rb N$ for $U/D=5$, $7.5$, $10$, and $15$, respectively. The ratio $T\rb Z/T\rb N$ therefore decreases smoothly with $U$, as expected from the atomic limit, where the zero reaches the band only at $m=1$, i.e., at $T=0$: since the zero moves approximately as $(U/2-J_*)m$, see~\cref{sec:scaling}, while the inner edge of the band lies below $U/2$ by an amount set by the hopping, the zero reaches the band at a magnetization closer and closer to saturation, $m(T\rb Z)\approx0.86$, $0.91$, $0.94$, and $0.96$. In all cases, however, the in-gap GFZs survive in a finite temperature window below $T\rb N$.

\begin{figure}[h]
    \centering
    \includegraphics[height=0.4\textwidth]{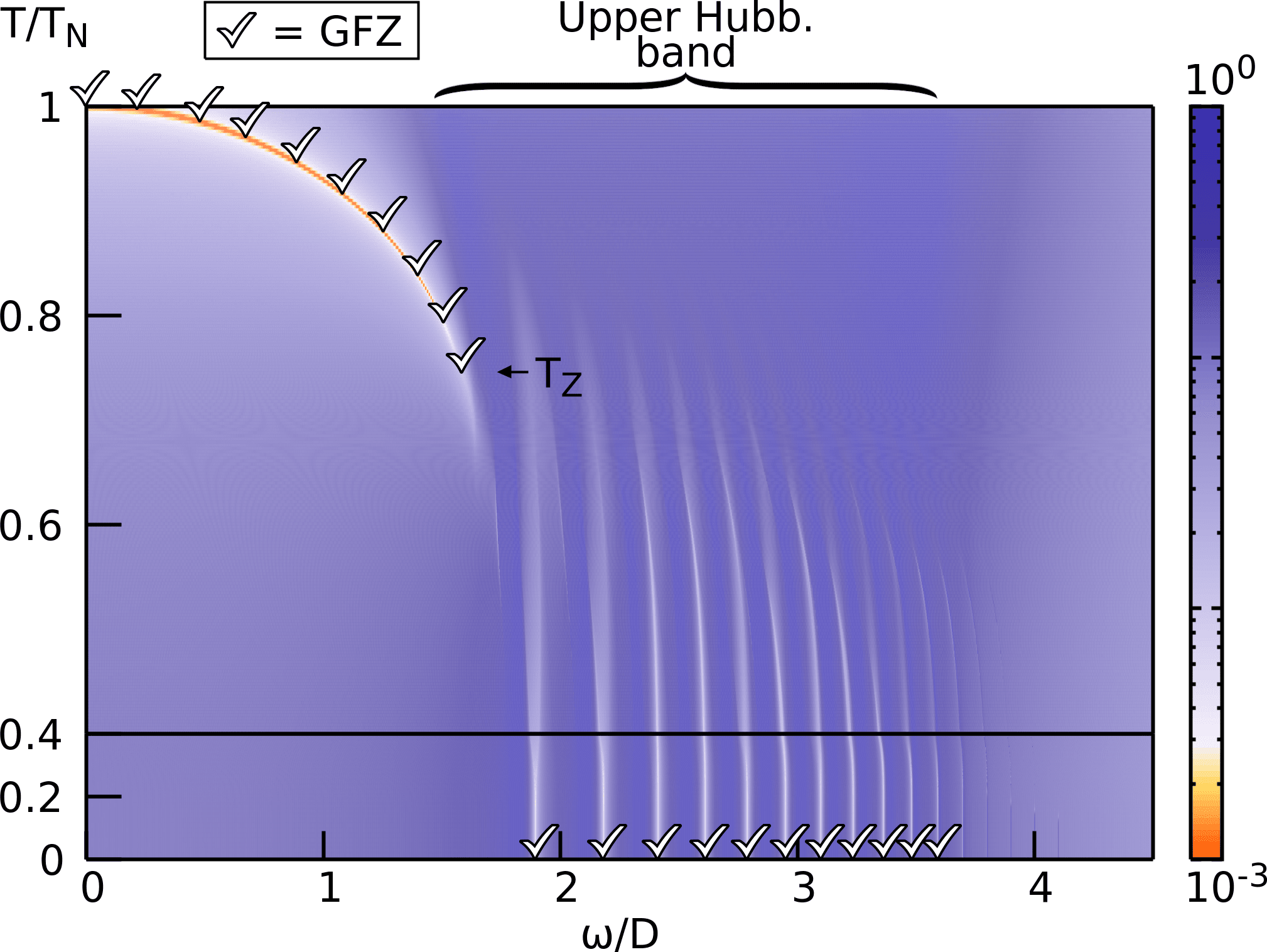}
    \caption{
    $\abs{\det\mat G\rb{Hub\up} (\Gamma, \omega+\iu\eta)}$, in units of $D^{-2}$, as a color map against $\omega>0$ (the map is symmetric under $\omega\to-\omega$) and $T/T\rb N$, with the temperature axis compressed below $0.4\,T\rb N$. Checkmarks indicate the GFZs. $U/D=5$, $\eta/D=10^{-6}$, 1000 continued-fraction planes.}
    \label{fig:detG_ticks}
\end{figure}
The mechanism behind the loss of the zero does not depend on the way we construct the lattice Green's function in~\cref{eq:Ghub}. Inverting~\cref{eq:Ghub} and using $1/G_\sigma = z-\Sigma_\sigma$, the determinant can be written exactly in terms of the local functions,
\begin{equation}
    \det\mat G\rb{Hub\up}(\vec k,z) = \frac{G_\up(z)\,G_\dw(z)}{1-\abs{t_{\vec k}}^2\,G_\up(z)\,G_\dw(z)} .
    \label{eq:detG_identity}
\end{equation}
A zero of $\det\mat G\rb{Hub\up}$ therefore coincides with a zero of $G_\up$ or of $G_\dw$, at the same frequency for every $\vec k$: since $G_\up$ and $G_\dw$ have the same poles, which differ only in their weights, a zero of one of them is never compensated by a pole of the other. The same holds for the determinant of the local Green's function, so that we can show the GFZs at the $\Gamma$ point, as in~\cref{fig:rho_criterion,fig:detG_ticks}, without loss of generality. The square lattice only enters through the prefactor of~\cref{eq:detG_identity}, which is smooth at $\omega_0$, while the zero and its tail are those of the Hubbardized $G_\up$, built from the Stumpf-Logan solution, which is exact for the $t$-$J$ model at $Z\to\infty$ in a N\'eel background. Accordingly, on the Bethe lattice of~\cref{sec:bethe}, where the DMFT step is exact, the in-gap zero sits at the same $\omega_0$ and is lost in the same way. The loss of the zero upon lowering the temperature is therefore not an artifact of the lattice construction and relies only on the Ansatz for $\Sigma_\sigma$, whereas the precise value of $T\rb Z$ depends on the criterion $\rho^*=1$.

\Cref{fig:detG_ticks} summarizes the result over the whole temperature range. The zero that sits at $\omega=0$ at $T\rb N$ moves to finite frequency in the AF phase and remains a GFZ inside the gap down to $T\rb Z$. Below $T\rb Z$ the in-gap line is still visible in the color map down to about $0.7\,T\rb N$, but only as a shallow minimum. Within the spin-polaron bands the situation is different. At $T=0$ there are no minority spins, and $G_\sigma$ is a sum of discrete spin-polaron poles with positive weights, so that exactly one GFZ lies between each pair of consecutive poles. At finite temperature these intra-spin-polaron-band GFZs gradually turn into minima. Since they are not related to the divergence of $\Sigma$ responsible for the Mott gap, we do not discuss them further.

\section{Derivation of the Scaling Factor for the Green's Function Zeros}
\label{sec:scaling}
In~\cref{M-fig:detG_schema} of the main text, the innermost zero of $\det\mat G\rb{Hub\up}(\vec k,z)$ moves away from $\omega=0$ following closely the staggered magnetization $m(T)$. According to~\cref{eq:detG_identity}, this zero is the zero of the Hubbardized Green's function $G_\up$ of~\cref{eq:G_hubbardized}, which we can evaluate analytically when the continued fractions~\cref{eq:GHole+,eq:GHole-} are truncated after a small number of planes. Temperature enters only through $m$, via $p_{\up,\dw}=(1\pm m)/2$ and $\omega\rb p=J_*m/2$.

Truncating at a single plane (atomic limit), the hole cannot move, and
\begin{equation}
    G_\up^{(0)}(z, m) = \frac{1-m}{2z - U} + \frac{1+m}{2z + U}
    \label{eq:G_hubbardized_0hop}
\end{equation}
has a single zero, at
\begin{equation}
    z_0^{(0)}(m) = \frac{U}{2}\, m ,
    \label{eq:G_hubbardized_0hop_zero}
\end{equation}
exactly and for any value of $m$. For $U/D=5$ this gives $z_0^{(0)}=2.5\,D\,m$.

The hopping enters first with two planes, where
\begin{equation}
    G_\up^{(1)}(z, m) = p_\dw\, G^{(1)}\rb{hole,+}(z) + p_\up\, G^{(1)}\rb{hole,-}(z),
    \label{eq:G_hubbardized_1hop}
\end{equation}
with
\begin{equation}
    G^{(1)}\rb{hole,\pm}(z) = \left[ z \mp \frac{U}{2} - t_*^2 \left( \frac{p_\up}{z \mp U/2 \mp \omega\rb p} + \frac{p_\dw}{z \mp U/2 \pm \omega\rb p} \right) \right]^{-1}.
\end{equation}
The condition $G_\up^{(1)}(z,m)=0$ is now a fifth-order polynomial equation in $z$. At $m=0$ its roots are $z=0$, $\pm U/2$ and $\pm\sqrt{U^2/4+t_*^2}$; we follow the one that starts at $z=0$, i.e.\ the continuation of the atomic zero, and expand it to first order in $m$:
\begin{equation}
    z_0^{(1)}(m) = \frac{U(U^2 - 4t_*^2)}{2(U^2 + 4t_*^2)}\, m + O(m^2).
    \label{eq:G_hubbardized_1hop_zero}
\end{equation}
The shift $\omega\rb p$, although itself linear in $m$, does not contribute at this order: near $z=0$ the hopping term is even in $\omega\rb p$, and its linear dependence on $m$ through $p_\sigma$ cancels, so $\omega\rb p$ enters only at $O(m^2)$.
Using $J_*=4t_*^2/U$, the coefficient reads as a correction to the atomic slope $U/2$:
\begin{equation}
    \frac{U(U^2 - 4t_*^2)}{2(U^2 + 4t_*^2)} = \frac{U}{2} - \frac{J_*U}{J_*+U} \simeq \frac{U}{2} - J_* \quad (J_*\ll U).
\end{equation}
The hopping therefore lowers the slope of the zero by approximately $J_*$. For $U/D=5$ and $t_*/D=0.5$ ($J_*/D=0.2$) this gives
\begin{equation}
    z_0^{(1)}(m) \simeq \left(\frac{U}{2}-J_*\right)m = 2.3\,D\,m,
\end{equation}
while the full coefficient gives $2.308\,D\,m$.

The curve $2.3\,D\,m(T)$ in~\cref{M-fig:detG_schema} is therefore most accurate close to $T\rb N$, where $m$ is small, and deviates at lower temperatures, where higher orders in $m$ and the deeper planes of the continued fraction become important.

\section{Additional Comments on the Different Approximations Involved}
\label{sec:approximations}
Equations~\cref{eq:GHole+} and~\cref{eq:GHole-} generate a continued fraction that can be truncated to arbitrary precision. In all our results we truncate it at 1000 planes, well beyond the roughly 100 planes needed to converge the spectral properties at the energy scales of the bands; the larger number is needed for the exponentially small tail of $\mathcalCM A_\up$ that controls $T\rb Z$, see~\cref{sec:gfz_tz}. Since the plane $n$ couples the frequency $z$ to $z\pm n\,\omega\rb p$, the frequency grid is chosen wide enough that every frequency shown in our figures is computed with the full number of planes.

The Stumpf-Logan solution generalizes the exact $T=0$ solution found by Strack and Vollhardt~\cite{Vollhardt} to finite temperature. The frequency-shifted Strack-Vollhardt continued fraction takes the simple form
\begin{equation}
    \left. G_{\up}(z) \right|_{T=0} = \cfrac{1}{z + U/2 - \cfrac{t_*^2}{z + U/2 - J_*/2 - \cfrac{t_*^2}{z + U/2 - J_* - \cfrac{t_*^2}{z + U/2 - 3J_*/2 - \dots}}}}.
\end{equation}
The Strack-Vollhardt Green's function, together with its finite-temperature extension by Stumpf and Logan, is the numerically exact solution of the $t$-$J$ model in a N\'eel background in the limit of infinite coordination number, $Z\to\infty$.
This solution rests on three conditions which become exact precisely because $Z\to\infty$:
\begin{itemize}
    \item \emph{Retraceable-path approximation} --- In a N\'eel background, every hop of the hole displaces a spin, and the local Green's function only receives contributions from paths that bring the hole back to its initial site with the background restored. This is the case for retraceable paths, along which the hole returns by retracing its own steps and thus puts every displaced spin back. A closed path that does not retrace itself leaves displaced spins behind and does not contribute, except for special loops (Trugman loops~\cite{wohlfeld2021}), whose weight relative to the retraceable paths scales as $1/Z$. As $Z\to\infty$, the hole therefore effectively moves on a loop-free, tree-like structure, regardless of the lattice geometry~\cite{Grusdt2018}, and neglecting loops is exact in this limit.
    \item \emph{Linear string potential} --- With loops excluded, each hop of the hole breaks a number of AF bonds proportional to $Z-2$, so the energy cost grows exactly linearly with the length of the path~\cite{Bulaevskii1968} (see also \cite{Grusdt2018,Nielsen2022}). The characteristic peak structure of the Strack-Vollhardt function is a direct signature of the bound states generated by this potential.
    \item \emph{Ising approximation} --- Quantum spin fluctuations are neglected, i.e., the AF background is treated as an Ising background --- which is precisely why the hole potential above comes out perfectly linear. As $Z\to\infty$ the transverse part of the spin-exchange operator, $S_+S_-$, becomes negligible relative to the longitudinal $S_zS_z$ term, so the cost of a spin flip is set essentially by the static field of the neighboring spins, and the Ising approximation becomes exact.
\end{itemize}
When we apply this solution to the square lattice, $Z=4$, none of these three conditions is strictly satisfied: loops, deviations from the linear string potential, and quantum spin fluctuations are all present at finite $Z$.
The same holds for the way temperature enters the construction. For $Z\to\infty$, temperature enters only through $m(T)$, via the spin occupations $p_\sigma$ and the string potential $\omega\rb p$: the thermal Ising background factorizes into single-spin occupations, and the thermal fluctuations of the local exchange field vanish. At $Z=4$, these fluctuations, which would broaden the string potential, are absent from our construction, as are spin dynamics, while $m(T)$ itself is taken at the mean-field level; thermal charge excitations, finally, are suppressed as $\eu^{-U/2T}$.
What is an exact result for Strack and Vollhardt therefore becomes, in our hands, an approximate Ansatz for the self-energy of the finite-dimensional Hubbard model, which we test in the next three sections.

\section{Polarized Hubbard Atom}
\label{sec:atom}
The single-site Hubbard Hamiltonian in the presence of an external magnetic field $h$ and chemical potential $\mu$ reads
\begin{equation}
    H\rp A = U n_{\up} n_{\dw} - h(n_{\up} - n_{\dw}) - \mu(n_{\up} + n_{\dw})
\end{equation}
where $U$ is the on-site Coulomb repulsion and $n_{\sigma} = c^\dagger_\sigma c_\sigma$ is the number operator for spin $\sigma$.

This system can be solved exactly at finite temperature. The Green's functions $G_\up \rp A (z)$ and $G_\dw \rp A (z)$, whose symmetry is broken by $h$, are first expressed in terms of the occupancies $\avg{n_\up}$ and $\avg{n_\dw}$ by replacing the Boltzmann factors accordingly, and hence in terms of the staggered magnetization $m = \avg{n_\up} - \avg{n_\dw}$.
The explicit dependence on $h$ is then dropped, leaving its effect only in the magnetization $m \ne 0$. The underlying idea is to use a fictitious field to seed the symmetry breaking, then remove it and study the spontaneous response of the system through $m$. At half-filling, the resulting Green's functions are
\begin{equation}
    G_\up \rp A (z) =
    \frac{\frac12 (1+m)}{z + U/2} + \frac{\frac12 (1-m)}{z - U/2} \quad \text{and} \quad
    G_\dw \rp A (z) =
    \frac{\frac12 (1-m)}{z + U/2} + \frac{\frac12 (1+m)}{z - U/2} ,
    \label{eq:atom_G}
\end{equation}
with corresponding self-energies~\cite[Eq. A9]{Taranto2012}
\begin{equation}
    \Sigma_\up \rp A (z) - \frac{U}{2}
    = \frac{U}{2} \frac{U/2-mz}{z-mU/2} \quad \text{and} \quad
    \Sigma_\dw \rp A (z) - \frac{U}{2}
    = \frac{U}{2} \frac{U/2 + mz}{z + mU/2} .
\label{eq:atom_sigma}
\end{equation}
\begin{figure}[h]
    \centering
    \includegraphics[height=0.3\textwidth]{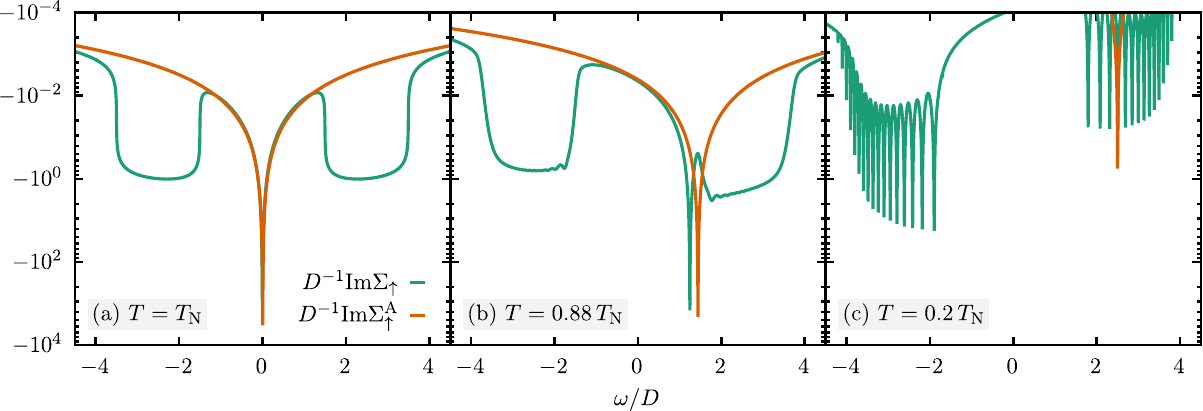}
    \caption{\textbf{Hubbard atom vs Hubbardized $t$-$J$ model.}
    Spin-$\up$ self-energies at (a) $T=T\rb N$, (b) $T=0.88\,T\rb N$ and (c) $T=0.2\,T\rb N$: the \enquote{Hubbardized} self-energy of~\cref{eq:hubbardized_sigma}, $\Im\Sigma_\up$ (green), and the self-energy of the polarized Hubbard atom of~\cref{eq:atom_sigma}, evaluated with the same magnetization $m(T)$, $\Im\Sigma_\up^{\scriptscriptstyle(A)}$ (orange). $U/D=5$, $\eta/D=0.002$, 1000 continued-fraction planes.}
    \label{fig:atom_self_energy}
\end{figure}
Of course, this toy model has clear limitations compared to a true antiferromagnet on a square lattice --- a single atom cannot sustain long-range order.
Nevertheless, the self-energy evolves with temperature in a qualitatively similar way to that of the full lattice problem, up to the point where a well-defined antiferromagnetic order develops, as illustrated in~\cref{fig:atom_self_energy}.
At $T\rb N$ the two self-energies share the same divergence at $\omega=0$, and slightly below $T\rb N$ the single pole of the atomic self-energy, at $\omega=mU/2$, tracks the position of the main peak of the Hubbardized self-energy $\Im\Sigma_\up$. At low temperatures, however, the atom misses the redistribution of spectral weight in the spin-polaron structure that marks the onset of long-range order. Despite this, the level of agreement at intermediate and high temperatures supports the use of the Hubbardized self-energy as a starting point for the Hubbard model construction.

\section{Hubbard Model on a Bethe Lattice}
\label{sec:bethe}
Starting from the \enquote{Hubbardized} $t$-$J$ self-energy $\Sigma_\sigma(z)$ of~\cref{eq:hubbardized_sigma}, we can also construct the Green's function of the Hubbard model on the Bethe lattice with infinite coordination number, on which the $Z\to\infty$ $t$-$J$ solution itself is defined. Within DMFT, and assuming a N\'eel background, the Weiss field $\mathcal{G}^0_{\sigma}$ obeys the simplified relation~\cite[Eq. 95]{Georges1996}
\begin{equation}
    \frac1{\mathcal G^0_{\sigma}(z)}=z-t_*^2 \GB{-\sigma}(z),
\label{eq:bethe_weiss_field}
\end{equation}
where $\GB{\sigma}$ denotes the spin-$\sigma$ local Green's function of the Hubbard model on the Bethe lattice, the symbol \enquote{$\bethe$} distinguishing it from its square-lattice counterpart, $\GS{\sigma}$, obtained by summing~\cref{eq:Ghub} over $\vec k$.
Combining this with the standard DMFT relation for the self-energy,
\begin{equation}
    \Sigma_\sigma(z) = \frac{1}{\mathcal{G}^0_{\sigma}(z)} - \frac{1}{\GB{\sigma}(z)},
\end{equation}
we obtain a coupled pair of equations:
\begin{equation}
\begin{cases}
    \GB{\up}(z) = \left( z - t_*^2 \GB{\dw}(z) - \Sigma_\up(z) \right)^{-1} \\
    \GB{\dw}(z) = \left( z - t_*^2 \GB{\up}(z) - \Sigma_\dw(z) \right)^{-1}
\end{cases} .
\label{eq:Ghub_bethe}
\end{equation}
Substituting one equation into the other reduces this to a quadratic equation, which can be solved exactly.
\begin{figure}[!ht]
    \centering
    \includegraphics[height=0.3\textwidth]{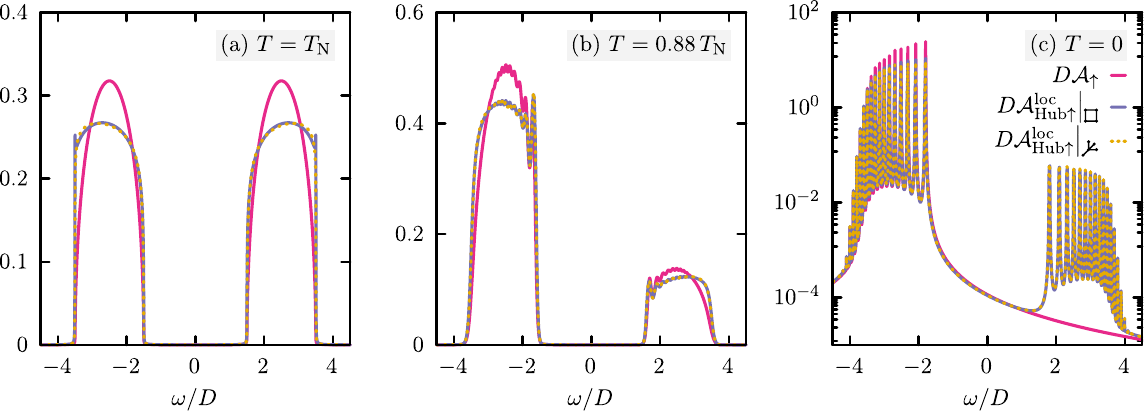}
    \caption{\textbf{Bethe lattice vs square lattice.}
    Spin-$\up$ spectral functions at (a) $T=T\rb N$, (b) $T=0.88\,T\rb N$ and (c) $T=0$ (logarithmic scale): the Hubbardized $t$-$J$ spectral function $\mathcalCM{A}_{\up}$ from~\cref{eq:G_hubbardized} (magenta), the local spectral function of the Hubbard model on the square lattice $\left.\mathcalCM{A}\rb{Hub\up}\rp{loc}\right|_{\sqlat}$ from~\cref{eq:Ghub} (purple), and its Bethe lattice counterpart $\left.\mathcalCM{A}\rb{Hub\up}\rp{loc}\right|_{\bethe}$ from~\cref{eq:Ghub_bethe} (yellow, dotted). $U/D=5$, $t=t_*/2$, $\eta/D=0.002$, 1000 continued-fraction planes, $1000\times1000$ $\vec k$-points.}
    \label{fig:bethe_spectral_function}
\end{figure}

The resulting spectral functions are shown in~\cref{fig:bethe_spectral_function}, together with the local spectral function of the Hubbardized $t$-$J$ model from which both are built. On the Bethe lattice the DMFT self-consistency~\cref{eq:Ghub_bethe} is exact, and the self-energy is used on the lattice on which the $t$-$J$ solution is itself exact, so this case provides a natural benchmark for the square lattice: the only approximation left is the Ansatz for $\Sigma_\sigma$. Since $\Sigma_\up$ diverges where $G_\up$ vanishes, the in-gap zero of $\GB{\up}$ lies at the same frequency $\omega_0$ as on the square lattice, on the same exponential tail, and is lost through the same mechanism (see~\cref{sec:gfz_tz}). The two lattice spectral functions are almost indistinguishable at all temperatures, which shows that inserting $\Sigma_\sigma$ into the Dyson equation of the square lattice, rather than into its natural Bethe-lattice setting, does not introduce artifacts and justifies our starting point. Both are broader than $\mathcalCM{A}_\up$, because the hopping is accounted for once in $\Sigma_\sigma$ and once more in the lattice Dyson equation; with $t=t_*/2$ this additional broadening, $4t^2=t_*^2$ in the second moment, is the same on the two lattices. This double counting could be removed by subtracting the hybridization from the self-energy, $\Sigma_\sigma(z)=z-t_*^2G_{-\sigma}(z)-1/G_\sigma(z)$, as in the DMFT relations~\cref{eq:bethe_weiss_field}: the lattice and local spectral functions would then have the same width by construction, but the GFZs would not move, since $\Sigma_\sigma$ still diverges exactly where $G_\sigma$ vanishes, and $G_{-\sigma}$ has no pole there; only the band edges, and with them the precise value of $T\rb Z$, would shift. At $T=0$ both lattice functions also carry weight in the upper Hubbard band, where $\mathcalCM{A}_\up$ has none, as discussed in~\cref{sec:construction}.

\section{Comparison with DMFT on the Bethe Lattice}
\label{sec:benchmark}
\begin{figure}[h]
    \centering
    \includegraphics[height=0.55\textwidth]{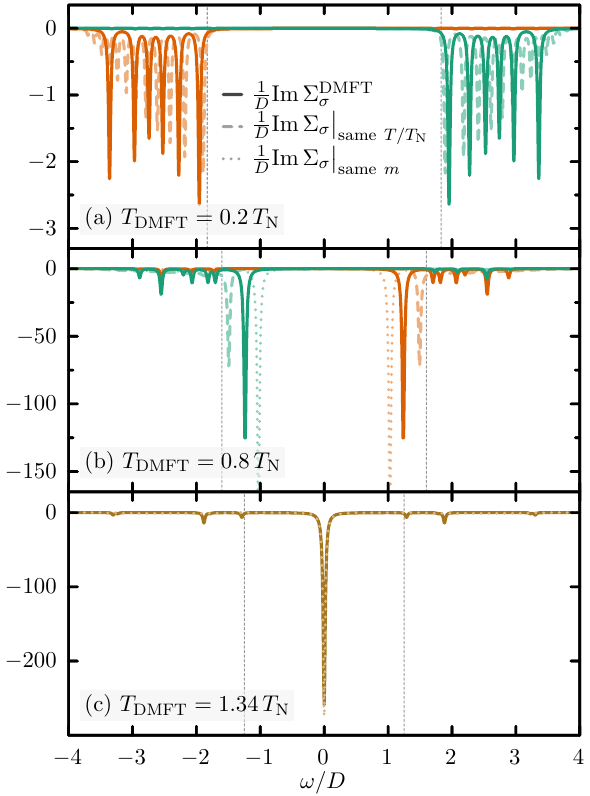}
    \caption{\textbf{Hubbardized self-energy vs DMFT.}
    Imaginary part of the Hubbardized self-energy of~\cref{eq:hubbardized_sigma}, $\Sigma_\sigma$, and of the DMFT self-energy of~\cite{sangiovanniPRB2006}, $\Sigma^{\mathrm{DMFT}}_\sigma$, for $\sigma=\up$ (orange) and $\sigma=\dw$ (green), at the three temperatures $T_{\mathrm{DMFT}}$ of the DMFT solution. In (a) and (b), $\Sigma_\sigma$ is shown at the same $T/T\rb N$ and, in (b), also at the same staggered magnetization, $m=0.46$, which our construction reaches at $T=0.925\,T\rb N$; these peaks are cut at the bottom of the panel. In (c), the DMFT solution is paramagnetic, and $\Sigma_\sigma$ is shown at the same magnetization, $m=0$; the two spin components coincide. The vertical dashed lines mark the spectral gap of~\cite{sangiovanniPRB2006}. $U/D=5$, $T\rb N=0.05\,D$, $\eta/D=0.02$, 300 continued-fraction planes.}
    \label{fig:benchmark}
\end{figure}

The Hubbardized self-energy can also be compared directly with the DMFT solution of the antiferromagnetic Hubbard model on the Bethe lattice of~\cite{sangiovanniPRB2006}, obtained with an exact-diagonalization impurity solver. That work raised the question that motivates ours, namely how the system evolves from the fully polarized antiferromagnet, whose gap is opened by the spin splitting of $\Re\Sigma$, to the paramagnetic Mott insulator, whose gap is opened by the $\sim\! U^2/\omega$ pole of $\Im\Sigma$. That calculation uses a semicircular density of states of half-bandwidth $D$ and $U=5D$, with $T\rb N=0.05\,D$. Our construction has the same parameters, since $D=2t_*$ and $T\rb N=J_*/4=t_*^2/U=0.05\,D$, so that the comparison in~\cref{fig:benchmark} involves no free parameter. The peaks of the DMFT self-energy, $\Sigma^{\mathrm{DMFT}}_\sigma$, have a Lorentzian half-width of about $0.02\,D$, and we evaluate $\Sigma_\sigma$ of~\cref{eq:hubbardized_sigma} with the same broadening.

Deep in the AF phase, panel~(a), both self-energies are different from zero only where the spectral weight of the corresponding spin lies, $\Im\Sigma_\up$ in the lower Hubbard band and $\Im\Sigma_\dw$ in the upper one, and both show the comb of spin-polaron peaks. The innermost peak of $\Im\Sigma_\up$ lies at $\omega=-1.89\,D$, against $-1.96\,D$ in DMFT, and the spacing between the peaks is similar. The DMFT solution resolves fewer peaks towards the outer edges of the bands, because of the finite number of bath sites.

Above $T\rb N$, panel~(c), the DMFT solution is paramagnetic, and we compare it with $\Sigma_\sigma$ at the same magnetization, $m=0$. Both self-energies reduce to the single pole at $\omega=0$ that opens the Mott gap, with weight $\int\dd\omega\,\abs{\Im\Sigma_\sigma}/\pi=5.3\,D^2$, against $5.0\,D^2$ in DMFT; for comparison, the weight in the Hubbard atom is $U^2/4=6.25\,D^2$. The small side peaks of $\Sigma^{\mathrm{DMFT}}_\sigma$ come from the discretization of the bath.

At intermediate temperatures, panel~(b), the two calculations show the same evolution: the pole at $\omega=0$ splits into two in-gap peaks, of $\Im\Sigma_\up$ at positive and of $\Im\Sigma_\dw$ at negative frequency, which move apart as $m$ grows. Their position, however, differs. In DMFT the peaks lie at $\omega=\pm1.23\,D$, whereas $\Sigma_\sigma$ has them at $\pm1.49\,D$ at the same $T/T\rb N$ and at $\pm1.03\,D$ at the same magnetization. The discrepancy comes mostly from $m(T)$: at $0.8\,T\rb N$ the DMFT solution has $m=0.46$, as given by the order parameter $\Delta_0=Um$ in~\cite{sangiovanniPRB2006}, while the mean-field magnetization of our construction is $m=0.71$. The two choices bracket the DMFT result, both in the position and in the weight of the in-gap peaks ($1.6\,D^2$ and $3.7\,D^2$, against $2.5\,D^2$). The Hubbardized self-energy therefore agrees with the DMFT one deep in the AF phase and above $T\rb N$, and reproduces the splitting of the Mott pole in between, with in-gap peaks shifted by about $0.2\,D$.

In~\cite{sangiovanniPRB2006}, the two in-gap peaks of panel~(b) were interpreted as precursors of the Mott pole of the paramagnetic insulator, without discussing their relation to the zeros of the Green's function or what becomes of them upon cooling. Our results identify them with the GFZ of the paramagnetic Mott insulator, split by the staggered magnetization, and show that their fate is decided by how close they get to the band edges, on the scale of the decay length $\xi$ of the band tails. At finite temperature, the exact-diagonalization calculation requires a small bath and a broadening comparable to $\xi$, which do not resolve this, whereas the real-frequency resolution of our construction allows us to follow the zeros until they merge with the bands at $T\rb Z$.

\bibliographystyle{apsrev4-2}
\bibliography{biblio}